\documentclass[reprint, superscriptaddress, amsmath, amssymb, aps, prl, floatfix,
]{revtex4-2}
\usepackage{cancel}
\usepackage{graphicx}
\usepackage{dcolumn}
\usepackage{bm}
\usepackage[normalem]{ulem}	

\usepackage[T1]{fontenc}
\usepackage{mathptmx}
\usepackage{etoolbox}
\usepackage{float}

\usepackage{enumerate}

\usepackage{cancel}
\usepackage{soul, xcolor}

\usepackage{physics}
\usepackage{xr}
\usepackage[colorlinks=true,citecolor=black,linkcolor=black,urlcolor=blue]{hyperref}
\newcolumntype{P}[1]{>{\centering\arraybackslash}p{#1}}

\newcommand{\dg}{\delta_{\rm g}}
\newcommand{\sigM}{\sigma_{\rm m}}

\newcommand\redsout{\bgroup\markoverwith{\textcolor{red}{\rule[0.5ex]{2pt}{0.4pt}}}\ULon}

\begin{document}

\title{Efficient transduction of information into stored free energy}

\author{Antonio Patr\'on Castro}%
\email{apatronc@sfu.ca}
\affiliation{Department of Physics, Simon Fraser University, Burnaby, British Columbia V5A 1S6, Canada}
\author{Prithviraj Basak}%
\affiliation{Department of Physics, Simon Fraser University, Burnaby, British Columbia V5A 1S6, Canada}
\author{Kensaku Chida}%
\affiliation{Department of Physics, Simon Fraser University, Burnaby, British Columbia V5A 1S6, Canada}
\affiliation{Basic Research Laboratories, NTT, Inc., 3-1 Morinosato-Wakamiya, Atsugi, Kanagawa 243-0198, Japan}
\author{John Bechhoefer}%
\email{johnb@sfu.ca}
\affiliation{Department of Physics, Simon Fraser University, Burnaby, British Columbia V5A 1S6, Canada}
\author{David A.\ Sivak}%
\email{dsivak@sfu.ca}
\affiliation{Department of Physics, Simon Fraser University, Burnaby, British Columbia V5A 1S6, Canada}


\begin{abstract}
    Szilard’s 1929 thought experiment proposed an information engine to convert acquired information into work and store it.  Physical implementations to date can either convert all information into work but not store it, or harness and store the equivalent of at most half the acquired information.  Here, we present a theoretical design of an information engine that combines the advantages of both approaches, achieving complete transduction of acquired information into stored gravitational free energy, at zero direct work cost. The engine consists of a heavy overdamped Brownian bead confined in a controllable $d$-dimensional harmonic trap. By performing a finite-precision measurement of the bead's coordinates orthogonal to gravity and dynamically updating the trap position and stiffness, the engine can transduce all information acquired from the orthogonal directions into free energy stored in the vertical displacement. Our work demonstrates that free-energy storage need not sacrifice information-processing efficiency.
\end{abstract}

\maketitle

Building on the early ideas of Maxwell~\cite{knot_tait_1911} and Szilard~\cite{szilard_entropie_1929,szilard_maxwell_2003}, the 20th and 21st centuries have witnessed a profound shift in our understanding of the Second Law of thermodynamics at the mesoscopic scale, and of how knowledge of a system's microscopic state can be used to influence subsequent dynamics and thermodynamic properties~\cite{parrondo_thermodynamics_2015,horowitz_thermodynamics_2014}. In particular, Landauer's principle~\cite{landauer_irreversibility_1961,bennett_thermodynamics_1982} establishes a thermodynamic cost associated with the erasure of information, providing a fundamental link between information and thermodynamics. This has motivated the practical application of these ideas in \textit{information engines}, devices that exploit information about a system's microscopic state to convert thermal fluctuations from the environment into useful work.

Over the past three decades, the development of stochastic thermodynamics~\cite{sekimoto_kinetic_1997,sekimoto_stochastic_2010,seifert_stochastic_2012,vandenbroeck_ensemble_2015,seifert_stochastic_2025} has led to a clear framework for understanding thermodynamic processes and fluctuations at the mesoscopic scale. Together with advances in experimental techniques, these developments have enabled the realization of information engines in a wide range of physical systems~\cite{toyabe_information_2010,camati_entropy_2016,koski_refrigerator_2015,cottet_quantum_2017,masuyama_conversion_2018,koski_szilard_2014,chida_power_2017,admon_experimental_2018,goerlich_experimental_2025,baldovin_optimal_2024,roldan_universal_2014,saha_nonequilibrium_2023,saha_bayesian_2022,saha_maximizing_2021,patron_harnessing_2026}, allowing the thermodynamic costs of information processing and erasure to be quantified~\cite{berut_verification_2012,jun_test_2014,koski_mutual_2014,hong_test_2016,ciliberto_landauers_2021,dago_information_2021,archambault_information_2025,abreu_extracting_2011,olsen_harnessing_2025,sartori_thermodynamic_2024,horowitz_information_2017,mandal_work_2012,deffner_information_2013,mandal_maxwell_2013}, and providing experimental tests of fluctuation theorems, thermodynamic speed limits, and the Second Law~\cite{barros_probabilistic_2024,paneru_reaching_2020,klinger_universal_2025,horowitz_nonequilibrium_2010,horowtiz_second_2015,horowitz_thermodynamic_2011,horowitz_thermodynamic_2020,guery-odelin_shortcuts_2022,korbel_quo_2026,tanogami_universal_2023,ito_stochastic_2020,shiraishi_speed_2018}.

Despite their diversity, information engines fundamentally trace back to Szilard’s original design~\cite{szilard_entropie_1929,szilard_maxwell_2003}: insert a partition to divide a box in half, measure which side a particle lies in, and isothermally expand that side to perform work on an external degree of freedom and store energy by lifting a mass. The Szilard engine serves as a benchmark where all the information acquired through measurements is directly harnessed and stored as useful energy.

\begin{figure}[H]
\centering
\includegraphics[width=1\columnwidth,height=0.2\columnwidth]{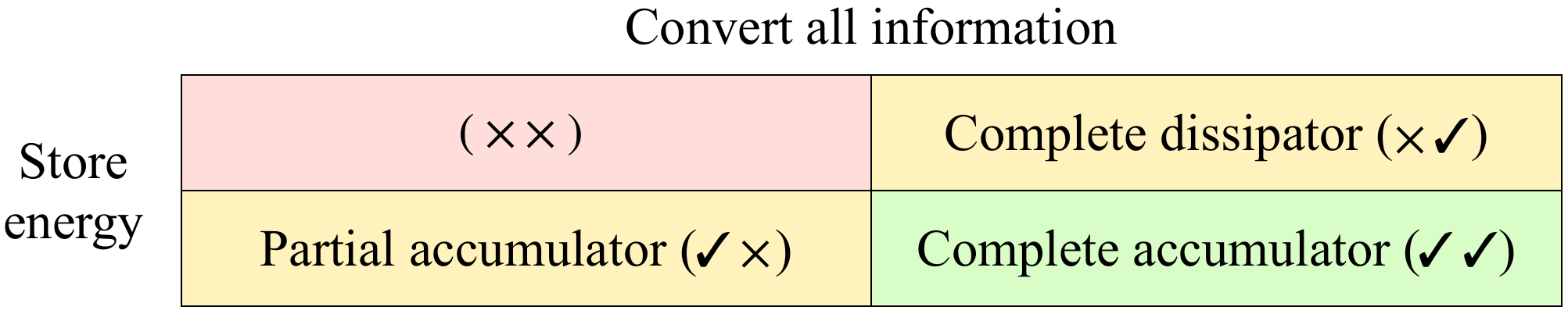}
\caption{Schematic showing different information-engine classes, based on how much of the information they exploit and whether they store free energy.
\textit{Complete dissipators} capture all information but do not store it ($\times \checkmark$); \textit{partial accumulators} capture information and store work from only some measurements ($\checkmark \times$).  The proposed \textit{complete accumulator} accomplishes both ($\checkmark \checkmark$). }
\label{fig:sketch-classes}
\end{figure}

Distinct aspects of the Szilard engine are implemented by two classes of information engines: \textit{complete dissipators} and \textit{partial accumulators}~\cite{goerlich_experimental_2025,paneru_colloidal_2020} (Fig.~\ref{fig:sketch-classes}). Complete dissipators exploit every measurement outcome to extract work, but without subsequent energy storage~\cite{roldan_universal_2014,koski_refrigerator_2015,cottet_quantum_2017,masuyama_conversion_2018,koski_szilard_2014,chida_power_2017,goerlich_piston-like_2025,hoek_piston-like_2026,chor_many-body_2023}. Since the work extracted from the system is ultimately supplied by the thermal bath, these information engines cool the bath. 

Partial accumulators, by contrast, extract work and store free energy at a rate quantified by output power, but employ only a subset of the available information~\cite{toyabe_information_2010,admon_experimental_2018,saha_nonequilibrium_2023,saha_bayesian_2022,saha_maximizing_2021,patron_harnessing_2026}: Information from unfavorable outcomes is discarded rather than exploited. For example, an engine acting on an overdamped Brownian bead subject to gravity can harness ``up'' fluctuations (but not ``down'' ones) to increase its average height, thereby storing gravitational free energy~\cite{saha_bayesian_2022,saha_maximizing_2021,saha_nonequilibrium_2023,patron_harnessing_2026,du_buisson_performance_2024}. 

In previous work~\cite{patron_harnessing_2026}, we studied an information engine consisting of a heavy overdamped Brownian bead in a $d$-dimensional harmonic potential. Building on partial accumulators based on the same physical setup in one dimension~\cite{saha_bayesian_2022,saha_nonequilibrium_2023,saha_maximizing_2021}, we showed that using positional information transverse to gravity can significantly increase the output power compared with that of one-dimensional counterparts. Unlike other partial accumulators, our engine applies feedback for every measurement outcome. Nevertheless, our work assumed error-free measurements, giving a vanishing transduction efficiency.

In this work, we introduce an information engine that realizes Szilard's original vision and overcomes the separate limitations of complete dissipators and partial accumulators to realize a \textit{complete accumulator} (Fig.~\ref{fig:sketch-classes}). Our new protocol transduces all information acquired from finite-precision measurements of the bead's transverse degrees of freedom (orthogonal to gravity) into stored gravitational free energy along the vertical degree of freedom (parallel to gravity). By partitioning the harnessing and storage functions in orthogonal coordinates, we reconcile the apparent tradeoff between complete information transduction and free-energy storage. 

\textit{Equations of motion}---We consider an optically trapped bead in $d$ spatial dimensions, whose dynamics is governed by the overdamped Langevin equation
\begin{equation}\label{eq:langevin}
    \gamma \, \dot{\boldsymbol{r}}'(t') = -\mathbb{K}'(t')\bigl[\boldsymbol{r}'(t')\!-\!\boldsymbol{\lambda}'(t')\bigr] - m{\rm \boldsymbol{g}} +\! \sqrt{2k_{\rm B} T \gamma}\, \, \boldsymbol{\eta}(t') \ ,
\end{equation}
for bead position $\boldsymbol{r}'(t')$ at time $t'$, harmonic trap center $\boldsymbol{\lambda}'(t')$, diagonal trap stiffness matrix $\mathbb{K}'(t') = \text{diag} \left[\boldsymbol{k}'(t')\right]$, friction coefficient $\gamma$, bead mass $m$ relative to the surrounding fluid, gravitational acceleration $g$, Boltzmann constant $k_{\rm B}$, and thermal-bath temperature $T$. The vector $\boldsymbol{\eta}(t')$ of Gaussian white-noise fluctuations of zero mean and correlations satisfies $\langle \eta^{(i)}(t_1') \, \eta^{(j)}(t_2')\rangle = \delta_{ij} \, \delta(t_1'-t_2'), \, \forall i, j = 1,..., d$. We nondimensionalize the problem by scaling lengths by the equilibrium standard deviation $\sigma_{0} \equiv \sqrt{k_{\rm B}T/k_{{0}}}$ of the bead position (for characteristic energy scale $k_{\rm B}T$), and time by the relaxation time $\tau_{\rm r} \equiv \gamma / k_{{0}}$, for isotropic stiffness $k_{{0}} \equiv k^{(i)}(t_0'), \ \forall i = 1, ..., d$ at the initial state. This yields the dimensionless variables $t \equiv t'/\tau_{\rm r}$, $\boldsymbol{r} \equiv \boldsymbol{r}'/\sigma_{0}$, $\boldsymbol{\lambda} \equiv \boldsymbol{\lambda}'/\sigma_{0}$ and $\boldsymbol{k} \equiv \boldsymbol{k}'/k_{0}$ and the dimensionless overdamped Langevin equation
\begin{equation}\label{eq:langevin-2}
    \dot{\boldsymbol{r}}(t) = -\mathbb{K}(t)\bigl[\boldsymbol{r}(t)-\boldsymbol{\lambda}(t)\bigr] - \boldsymbol{\dg} + \sqrt{2} \, \boldsymbol{\eta}(t) \ ,
\end{equation}
where $\dg \equiv mg/(k_{{\rm 0}}\sigma_{{\rm 0}})$ is a dimensionless parameter quantifying the gravitational force relative to the amplitude of thermal fluctuations. To simplify the analysis and aid physical interpretation, we choose an orthogonal coordinate system $\boldsymbol{r} = (\boldsymbol{r}^{\perp}, z)$, $\boldsymbol{\lambda} = (\boldsymbol{\lambda}^{\perp}, \lambda^{(z)})$, and $\boldsymbol{k} = (\boldsymbol{k}^{\perp}, k^{(z)})$, where $z$ is the degree of freedom parallel to gravity and $\boldsymbol{r}^{\perp} \equiv (x^{(1)},x^{(2)},...,x^{(d-1)})$, $\boldsymbol{\lambda}^{\perp} \equiv (\lambda^{(1)},\lambda^{(2)},...,\lambda^{(d-1)})$, and $\boldsymbol{k}^{\perp} \equiv (k^{(1)},k^{(2)},...,k^{(d-1)})$ denote the respective $(d\!-\!1)$-dimensional transverse components of the bead, the trap center, and the stiffness. With this choice, $z$ is subject to both gravity and the harmonic trap, while the transverse degrees of freedom $\boldsymbol{r}^{\perp}$ are subject to the trap alone.

The total, time-dependent potential for the bead combines the optical harmonic trap and gravity,
\begin{equation}\label{eq:potential}
V\bigl(\boldsymbol{r},\boldsymbol{\lambda},\boldsymbol{k}\bigr) = \tfrac{1}{2}(\boldsymbol{r}-\boldsymbol{\lambda})^{\top}\mathbb{K}(\boldsymbol{r}-\boldsymbol{\lambda}) +  \dg\ \boldsymbol{r}^{\top}\hat{\boldsymbol{z}} \ ,
\end{equation}
for unit vector $\hat{\boldsymbol{z}}$. Since $\mathbb{K}$ is diagonal, the total potential can be written as the sum of independent potentials for each degree of freedom. In particular, it is useful to split it into parallel and orthogonal components $V = V^{\perp} + V^{\parallel}$, with
\begin{subequations}
    \begin{align}
    V^{\perp}\bigl(\boldsymbol{r}^{\perp}-\boldsymbol{\lambda}^{\perp},\boldsymbol{k}^{\perp}\bigr) &= \sum_{i=1}^{d-1}\tfrac{1}{2}k^{(i)}\bigl(x^{(i)}-\lambda^{(i)}\bigr)^2 \ ,
    \\
V^{\parallel}\bigl(z,\lambda^{(z)},k^{(z)}\bigr) &= \tfrac{1}{2}k^{(z)}\bigl(z-\lambda^{(z)}\bigr)^2 + \dg \, z \ .
    \end{align}
\end{subequations}
Our notation highlights that $V^{\perp}$ depends on the bead's transverse position and the trap center only through the relative displacement $\boldsymbol{r}^{\perp}-\boldsymbol{\lambda}^{\perp}$, reflecting the translational invariance of the harmonic confinement. The time dependence of the total potential enters through the trap position $\boldsymbol{\lambda}$ and stiffnesses $\boldsymbol{k}$, which are control parameters that can be externally altered as part of a protocol.

For the protocols considered here, since the bead's initial distribution is Gaussian and evolves under a quadratic potential~\eqref{eq:potential} throughout the cycle, the probability distribution $p_t(\boldsymbol{r})$ remains Gaussian at all times. Moreover, because the potential is separable, the distribution factors as the product of independent Gaussian distributions for each degree of freedom. Throughout the cycle, the dynamics are therefore fully characterized by the evolution of each degree of freedom's mean and standard deviation.

\begin{figure}[t]
\centering
\includegraphics[width=1\columnwidth,height=0.7\columnwidth]{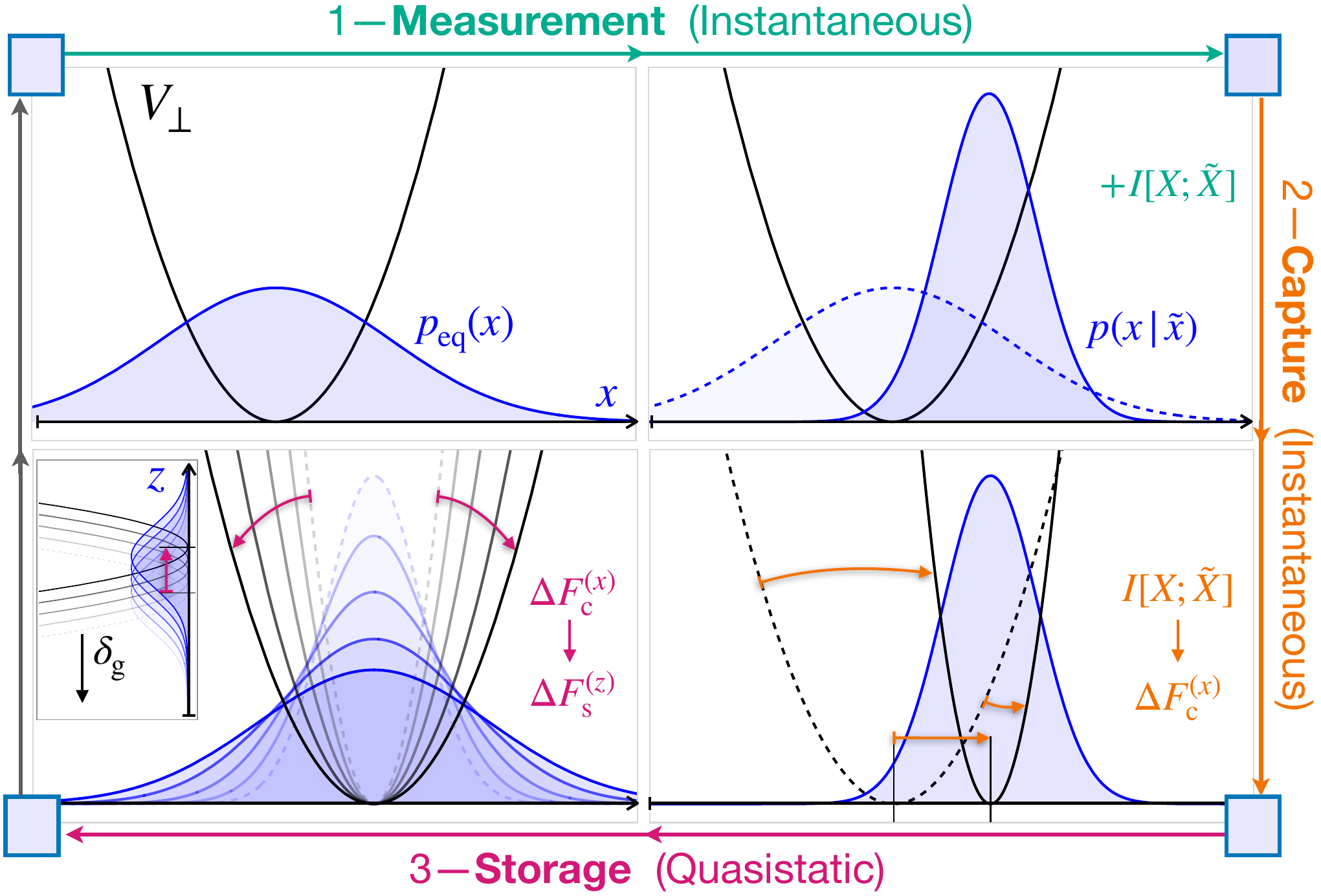}
\caption{Schematic showing the three information-engine stages (1--3) for $d\!=\!2$. Each panel shows the trap potential (black curves) and probability distributions (colored curves with shaded areas) along the transverse coordinate $x$. Lower-left inset: corresponding quantities along the vertical coordinate $z$. Arrows: changes in the trap potential parameters, color-coded by engine stage. Curved arrows: stiffness changes; straight arrow: trap-center displacement. Solid curves: current system state; dashed curves: immediately preceding state.}
\label{fig:sketch-engine}
\end{figure}

\textit{Information-engine cycle}---Our information engine operates cyclically to harness the information acquired from individual measurements of the bead's transverse coordinates and store it as gravitational free energy along the $z$ direction. The cycle consists of three stages (Fig.~\ref{fig:sketch-engine}): first, \textit{Measurement}; second, \textit{Capture}; and finally, \textit{Storage} of the captured free energy. Below, we separately describe each cycle stage in detail. In particular, we analyze the energetic contributions during each stage, namely, the work $W$ done by the trap on the system, the equilibrium free-energy change $\Delta F$, and the information $I$ acquired through the measurement. These quantities are constrained by the generalized Second Law~\cite{hasegawa_generalization_2010,parrondo_thermodynamics_2015}, $W \geq \Delta F - I$.

For a \textit{pure} information engine, the average work done on the system vanishes, and the engine is therefore powered exclusively by information. This allows us to define the transduction efficiency $\eta \equiv \Delta F / I$, the fraction of the information acquired through the measurement that is transduced into free energy. Setting $W=0$ in the Second Law dictates that $\Delta F \leq I$, and hence $\eta\leq1$.

Since the transverse degrees of freedom are indistinguishable and independent, we carry out our analysis for $d\!=\!2$, for the sake of simplicity and clarity. Thus $\boldsymbol{r}=(x,z)$, with $x$ the only transverse degree of freedom, and, analogously, $\boldsymbol{\lambda} = (\lambda^{(x)}, \lambda^{(z)})$ and $\boldsymbol{k}=(k^{(x)},k^{(z)})$. The generalization to $d\!-\!1$ transverse coordinates is straightforward and will be stated explicitly when relevant to the discussion. 

During both the \textit{Measurement} and \textit{Capture} stages, the vertical potential is not modified, so that the bead's $z$ coordinate remains at equilibrium. Consequently, all thermodynamic quantities computed during these stages depend exclusively on the transverse degrees of freedom $\boldsymbol{r}^{\perp}$, consistent with the factorization of the probability distribution.

\textit{Measurement (Fig.~\ref{fig:sketch-engine}, stage 1)}---Before the start of a new engine cycle, the system is at equilibrium with the thermal bath. The initial state is therefore the equilibrium distribution
\begin{subequations} 
\begin{align}
p_{\rm eq}(\boldsymbol{r}) &= p_{\rm eq}(z) \, p_{\rm eq}(x)
\\
&= \mathcal{N}\bigl(z \, | \, \lambda^{(z)}_0-\dg;1\bigr) \,
    \mathcal{N}\bigl(x \, | \, \lambda_0^{(x)} ;1\bigr) \ ,
\end{align}
\end{subequations}
for normal (Gaussian) distribution $\mathcal{N}(x \, | \, \mu;\sigma^2)$ over $x$ with mean $\mu$ and standard deviation $\sigma$, and initial trap position $\boldsymbol{\lambda}_{0} = (\lambda_0^{(x)},\lambda_0^{(z)})$. The engine cycle begins with an instantaneous measurement of the bead's transverse component $x$ at $t = t_0$. The measurement outcome $\tilde{x}$ is Gaussian distributed with mean $x$ and variance $\Omega^{-1}$, for squared signal-to-noise ratio (SNR) $\Omega\equiv(\sigma_0/\sigM)^{2}$ quantifying the relative contributions of thermal motion and measurement noise $\sigM$. 

The marginal distribution of the measurement outcome is
\begin{subequations}\label{eq:measurement-dist}
    \begin{align}
        p(\tilde{x}) &= \int_{-\infty}^{+\infty} {\rm d}x \ p(\tilde{x} \, | \, x)\ p_{\rm eq}(x)
        \\
        &= \mathcal{N}\bigl(\tilde{x} \, | \, \lambda_{0}^{(x)},1+\Omega^{-1}\bigr) \ .
    \end{align}
\end{subequations}
Using Bayes' theorem, $p(x|\tilde{x})\,p(\tilde{x}) = p(\tilde{x} \, | \, x)\,p_{{\rm eq}}(x)$, gives the posterior distribution for the bead's transverse coordinate $x$ conditioned on the measurement outcome $\tilde{x}$,
\begin{equation}\label{eq:posterior}
    p(x\,|\,\tilde{x}) = 
    \mathcal{N}\!\left(x \ \biggr| \ 
    \frac{\lambda_{0}^{(x)} + \Omega \tilde{x}}{1 + \Omega},
    \frac{1}{1 + \Omega}\right) \ .
\end{equation}
Upon performing a measurement with outcome $\tilde{x}$, our belief about the distribution for $x$ switches from $p_{{\rm eq}}(x)$ to $p(x|\tilde{x})$. Interestingly, while the mean of the posterior distribution $p(x|\tilde{x})$ depends on the measurement outcome $\tilde{x}$, the variance is independent of $\tilde{x}$.

The thermodynamic impact of the measurement is quantified by the mutual information between the random variables $X$ (the bead's $x$ coordinate) and $\tilde{X}$ (the measurement outcome),
\begin{subequations}\label{eq:mutual-info}
    \begin{align}
        I[X; \tilde{X}] 
        &\equiv \int_{-\infty}^{+\infty} {\rm d}x \int_{-\infty}^{+\infty}  {\rm d}\tilde{x} \  
        p(x, \tilde{x})\,
        \ln \!\frac{p(x, \tilde{x})}{p_{{\rm eq}}(x) p(\tilde{x})} \label{subeq:mutual-info-1}
        \\
        &= \tfrac{1}{2}\ln (1+\Omega)
         \ , \label{subeq:mutual-info-2}
    \end{align}
\end{subequations}
for the joint distribution 
$p(x, \tilde{x}) = p(x|\tilde{x})p(\tilde{x})$.

For a given measurement outcome $\tilde{x}$, the integral over $x$ in \eqref{subeq:mutual-info-1} gives the relative entropy (Kullback-Leibler divergence) between the posterior $p(x|\tilde{x})$ and prior $p_{\rm eq}(x)$ distributions. Making a measurement $\tilde{X} = \tilde{x}$ can be interpreted as conditioning on a particular outcome, effectively selecting the subensemble of realizations of the stochastic process $\tilde{X}$ consistent with $\tilde{x}$~\cite{van_kampen_stochastic_1992}. This conditioning physically amounts to preparing the system in a nonequilibrium state described by the posterior distribution $p(x|\tilde{x})$. Given the distribution over measurement outcomes $p(\tilde{x})$, the associated mutual information $I[X;\tilde{X}]$ quantifies the reduction in our uncertainty about the bead’s position. If the potential is not modified after the measurement, the system relaxes back to its original equilibrium distribution $p_{{\rm eq}}(x)$, dissipating the information acquired through the measurement.

For the general $d$-dimensional case, the mutual information between the 
bead's $d\!-\!1$ transverse components $\boldsymbol{R}^{\perp}$ and the ($d\!-\!1$)-dimensional measurement outcome $\tilde{\boldsymbol{R}}^{\perp}$ decomposes, 
\begin{subequations}\label{eq:info-d-dim}
\begin{align}
I\bigl[\boldsymbol{R}^{\perp}; \, \tilde{\boldsymbol{R}}^{\perp}\bigr] &= \sum_{i=1}^{d-1} I\bigl[X^{(i)}; \, \tilde{X}^{(i)}\bigr]
\\
&= \frac{d\!-\!1}{2} \ln (1+\Omega) \ .
\end{align}
\end{subequations}
Since the transverse degrees of freedom are independent and measured with the same uncertainty, the mutual information scales linearly with their dimension.  

\textit{Capture (Fig.~\ref{fig:sketch-engine}, stage 2)}---Immediately after performing the measurement, at $t = t_0^+$ we instantaneously modify the potential to lock the system into a new equilibrium state given by the posterior $p(x|\tilde{x})$, hence harnessing the information acquired during the measurement~\cite{hasegawa_generalization_2010,esposito_harvest2_2011,parrondo_thermodynamics_2015}. This requires $p(x|\tilde{x})$ to be a Boltzmann distribution~\cite{esposito_harvest2_2011,granger_reversible_2016}, $p(x|\tilde{x}) \propto \exp \{-V^{\perp}\bigl(x-\lambda_{0^+}^{(x)},k_{0^+}^{(x)}\bigr)\}$, for modified potential
\begin{equation}\label{eq:potential-posterior}
    V^{\perp}\bigl(x-\lambda_{0^+}^{(x)},k_{0^+}^{(x)}\bigr) =
    \tfrac{1}{2}(1+\Omega)
    \left(
    x-\frac{\lambda_{0}^{(x)} + \Omega \tilde{x}}{1 + \Omega}
    \right)^2 \ .
\end{equation}
The subscript "$0^+$" denotes parameters evaluated at $t = t_0^+$. The corresponding feedback rules are
\begin{subequations}
\begin{align}
    \label{eq:trapPos}
    \lambda_{0^+}^{(x)}
    &=\frac{\lambda_{0}^{(x)} + \Omega \tilde{x}}{1 + \Omega} \ ,
    \\
    k_{0^+}^{(x)}
    &=1+\Omega\ .
\end{align}
\end{subequations}

Perhaps surprisingly, free-energy capture is maximized by moving the trap to a position that is \textit{not} the measurement location $\tilde{x}$~\cite{abreu_extracting_2011}: The posterior distribution combines the prior mean $\lambda_0^{(x)}$ (given that the system is initially at equilibrium) with the measurement outcome $\tilde{x}$, weighted by $\Omega$, thus placing the Bayesian estimate in between.

In the limit of high measurement precision ($\Omega\gg1$), the measurement outcome $\tilde{x}$ provides an accurate estimate of the bead's true position, and the trap center therefore tracks the bead ($\lambda_{0^+}^{(x)} \to \tilde{x}$), similar to feedback-cooling protocols~\cite{lee_experimentally-achieved_2018}. Moreover, for any $\Omega$, capture involves stiffening the trap, as measurements on average always reduce positional uncertainty. Consequently, the new equilibrium distribution is narrower than the initial one. In contrast, for low measurement precision ($\Omega\ll1$), the measurement provides little information about the bead's position, so that the posterior distribution differs only slightly from the prior. The trap parameters change negligibly ($\lambda_{0^+}^{(x)} \to \lambda_{0}^{(x)} $ and $k_{0^+}^{(x)}\to k_{0}^{(x)}$).
  
The work required for the instantaneous variation of the potential (averaged over all possible measurement outcomes) during the \textit{Capture} (``c'') stage is
the difference between the equilibrium average potential energies before and after the instantaneous modification:
\begin{align}\label{eq:work}
    W_{\rm c}^{(x)} \equiv&
    \int_{-\infty}^{+\infty} {\rm d}x \int_{-\infty}^{+\infty}  {\rm d}\tilde{x}\
     p(x,\tilde{x}) \nonumber\\
     & \times\left[V^{\perp}\bigl(x-\lambda_{0^+}^{(x)},k_{0^+}^{(x)}\bigr)-
    V^{\perp}\bigl(x-\lambda_0^{(x)}, 1\bigr)\right] \ .
\end{align}
Since both potentials are quadratic and since the system is in equilibrium before and after the measurement-plus-sudden-transformation, the work vanishes, $W_{\rm c}^{(x)} = 0$ (see SM I for a proof based on equipartition). For $d$ dimensions, the work done on each transverse degree of freedom vanishes, as does the total work done on the system.

For fixed trap parameters, the bead's equilibrium free energy in $d$ dimensions is 
\begin{subequations}\label{eq:free-energy}
\begin{align}
    F(\boldsymbol{\lambda}, \boldsymbol{k}) 
    &\equiv
    -\ln
    \int_{\mathbb{R}_d} {\rm d}\boldsymbol{r}\,
    \exp\!\left\{-V\bigl(\boldsymbol{r},\boldsymbol{\lambda},\boldsymbol{k}\bigr)\right\}
    \\
    &= \tfrac{1}{2}\sum_{i=1}^{d-1}\ln k^{(i)} + \tfrac{1}{2}\ln k^{(z)} - \frac{\delta_{\rm g}^2}{2k^{(z)}} + \delta_{\rm g} \lambda^{(z)} \ ,
\end{align}  
\end{subequations}
which is the sum of independent free energies for each degree of freedom. Following the instantaneous change of potential, the stored free energy along the transverse directions is thus
\begin{subequations}\label{eq:stored-free-energy-x}
\begin{align}
    \Delta F^{\perp}_{\rm c} &\equiv
    \sum_{i=1}^{d-1}\left[F^{(i)}\bigl(k^{(i)}_{0^+}\bigr)-F^{(i)}(1)\right]
    \\
    &=\frac{d-1}{2}\ln(1+\Omega) \ .
    \label{subeq:stored-free-energy-2}
\end{align}
\end{subequations}
Comparing Eqs.~\eqref{subeq:stored-free-energy-2} and \eqref{eq:info-d-dim}
gives $\Delta F^{\perp}_{\rm c}=I[\boldsymbol{R}^{\perp}; \tilde{\boldsymbol{R}}^{\perp}]$ and hence the transduction efficiency is $\eta = 1$: the mutual information acquired from a single measurement of the bead's transverse coordinates is completely transduced into free energy stored in the transverse directions. 

\textit{Storage (Fig.~\ref{fig:sketch-engine}, stage 3)}---Finally, we transduce the free energy captured (in response to the measurement) along the $d\!-\!1$ transverse directions into gravitational free energy stored along the $z$ direction. To this end, we first consider a protocol of finite duration $\tau$, in which we smoothly decompress the transverse components of the trap from their post-measurement values $k_{0^+}^{(i)}$ back to their original equilibrium values $k_{0}^{(i)}=1$, while simultaneously moving the trap center $\lambda^{(z)}(t)$ to store gravitational free energy, and then we take the quasistatic limit $(\tau \to \infty)$.

Since the trap components along the different directions are independent, the work performed during the \textit{Storage} (``s'') stage can be decomposed as
\begin{equation}\label{eq:work-quasistatic}
    W_{\rm s}(\tau) = \Delta F_{\rm s}^{(z)} + \Delta F_{\rm s}^{\perp} + W_{\rm ex}(\tau)\ ,
\end{equation}
with $\Delta F_{\rm s}^{(z)} = \dg \, \Delta\lambda^{(z)}$ the corresponding change in gravitational free energy along the $z$ direction, for trap-center movement $\Delta\lambda^{(z)}$ and constant $k^{(z)}= 1$, stemming from Eq.~\eqref{eq:free-energy}, and $\Delta F^{\perp}_{\rm s}=-\Delta F^{\perp}_{\rm c}<0$ the quasistatic work extracted during the transverse decompression. Here $W_{\rm ex}(\tau) \geq 0$ is the irreversible work, which is proportional to the total entropy production~\cite{seifert_entropy_2005}, and only vanishes for quasistatic protocols (SM II has details).

\begin{figure}
\centering
\hspace*{-0.3cm}
\includegraphics[width=1.03\columnwidth,height=0.92\columnwidth]{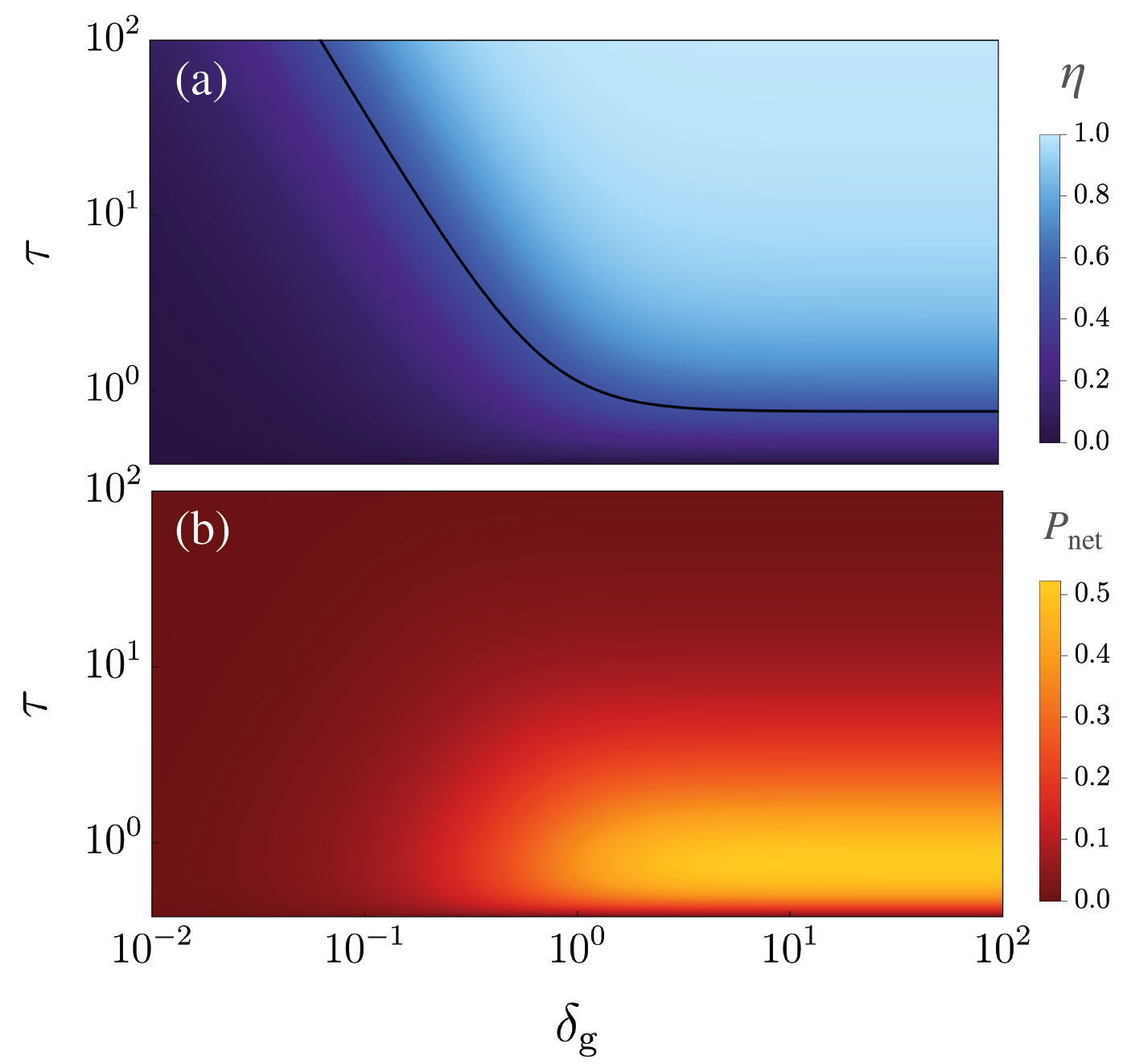}
\caption{Heatmaps of (a) the transduction efficiency $\eta$ and (b) the output power $P_{\rm net}$ as functions of the protocol duration $\tau$ and the scaled gravitational force $\dg$, for fixed squared SNR $\Omega=4$ and $d=2$ dimensions. Black curve in (a): $\eta=1/2$ contour.}
\label{fig:heatmap}
\end{figure}

For a purely information-driven engine, we require that no net work be performed on the system over the entire cycle. Since the \emph{Capture} stage requires no work ($W_{\rm c}^{(i)}=0$), we choose $\Delta\lambda^{(z)}$ such that the work during the finite-duration transformation also vanishes ($W_{\rm s}(\tau)=0$). For any finite duration $\tau$, the protocol requires excess work and hence $\Delta F_{\rm s}^{(z)} < \Delta F_{\rm c}^{\perp}$. The output power $P_{\rm net} \equiv \Delta F_{\rm s}^{(z)}/\tau$ quantifies the rate at which free energy is stored. 

Figure~\ref{fig:heatmap} shows $\eta$ and $P_{\rm net}$ as functions of protocol duration and the scaled gravitational force. For $\delta_{\rm g} \gg 1$, the output power is maximized for a short but finite duration $\tau^*$ (see SM II, which builds on existing results~\cite{liberzon_calculus_2012,schmiedl_optimal_2007,plata_optimal_2019,albay_realization_2020,yonggun_virtual_2012,tanogami_universal_2023}), giving maximal output power
\begin{equation}\label{eq:max-power}
    P_{\rm net}^* =\frac{d\!-\!1}{16}\left[\ln(1+\Omega)\right]^2 \left(1-\frac{1}{\sqrt{1+\Omega}}\right)^{-2} \ .
\end{equation}
This increases with $\Omega$ and $d$ and gives a universal efficiency at maximum power of $\eta^* = 1/2$. This universality has been reported for irreversible heat engines in the linear-response regime~\cite{broeck_thermodynamic_2005,esposito_efficiency_2010} and for overdamped dynamics~\cite{schmiedl_efficiency_2003,abreu_extracting_2011}.

The transduction efficiency $\eta$ increases with the protocol duration $\tau$. In the quasistatic limit ($\tau \to \infty$) the excess work vanishes, and the total work vanishes when the trap-center displacement is 
\begin{equation}
    \Delta\lambda^{(z)} = \frac{d\!-\!1}{2\dg}\ln(1+\Omega) \ .
\end{equation}
Consequently, $\Delta F^{(z)}_{\rm s} = I[\boldsymbol{R}^{\perp}; \tilde{\boldsymbol{R}}^{\perp}]$, giving transduction efficiency $\eta\!=\!1$ for this stage as well (see top region in Fig.~\ref{fig:heatmap}a). Therefore, the mutual information acquired from the measurement of the bead's transverse coordinates is perfectly transduced into gravitational free energy stored in the bead's vertical coordinate.

\textit{Discussion}---
We have presented an information engine that realizes Szilard's original proposal: It completely transduces the information obtained through finite-precision measurements of a system's microscopic state into stored gravitational energy. By using additional degrees of freedom to split the functions of harnessing thermal fluctuations and storing free energy~\cite{patron_harnessing_2026}, this engine combines the advantages and overcomes the limitations of the two broad classes of one-dimensional information engines~\cite{goerlich_experimental_2025}: complete dissipators that completely harness the acquired information but do not store free energy, and partial accumulators that store free energy at the cost of substantial information loss.

The engine achieves a three-step, perfect transduction of information into gravitational free energy. The mutual information acquired through measurement is transduced entirely into captured transverse free energy ($I\to \Delta F^{\perp}_{\rm c}$) without input work. This is possible because the instantaneous transformation between the prior and posterior equilibrium states leaves the average potential energy unchanged. Physically, the work done by compressing the trap (hence the transverse free-energy gain) is exactly compensated by the work associated with shifting the transverse trap center. This captured free energy is then transduced entirely into stored gravitational free energy along the vertical direction through a quasistatic protocol ($\Delta F^{\perp}_{\rm c}\to \Delta F^{(z)}_{\rm s}$). The work $-\Delta F^{\perp}_{\rm c}$ extracted during transverse decompression exactly compensates the work $\Delta F^{(z)}_{\rm s}$ required to raise the trap, yielding zero net work per cycle. Both stages saturate the generalized Second Law~\cite{parrondo_thermodynamics_2015,hasegawa_generalization_2010}, thus realizing perfect information-to-free-energy transduction.

The intermediate states of our engine cycle are equilibrium Boltzmann distributions. Building on our finite-duration analysis of the \textit{Storage} stage, unlocking the interplay between output power $P_{\rm net}$ and transduction efficiency $\eta$, a natural direction for future work is to extend our framework to steady-state engines connecting nonequilibrium states. This would provide a bridge between partial accumulators that achieve maximal output power at vanishingly short engine-cycle durations~\cite{admon_experimental_2018,paneru_colloidal_2020,saha_maximizing_2021,patron_harnessing_2026} and the present engine, which achieves maximal efficiency in the quasistatic limit, at vanishing power.

Another important direction for future work involves the experimental realization of the $d\!=\!2$ and $d\!=\!3$ information engines building on existing $d\!=\!1$ information engines consisting of optically trapped colloids in water~\cite{du_buisson_performance_2024,saha_maximizing_2021,saha_bayesian_2022,yonggun_virtual_2012}. Other promising directions include exploring information-to-free-energy transduction across different dynamical regimes and environments, including underdamped motion~\cite{dago_adiabatic_2023,dago_dynamics_2022,dago_information_2021,sanders_minimal_2025,sanders_minimal_2025,archambault_inertial_2024,archambault_information_2025,kumasaki_thermodynamic_2026} or nonequilibrium active noise~\cite{saha_nonequilibrium_2023,paneru_2022_colossal,garcia_optimal_2025,malgaretti_szilard_2022,cocconi_efficiency_2024,datta_second_2022,lee_brownian_2020}.

\textit{Acknowledgments}---This work was supported by Natural Sciences and Engineering Research Council of Canada (NSERC) Discovery Grants (JB, DAS) and by Discovery Accelerator Supplement RGPIN-2020-04950 (DAS), an NSERC Alliance International Collaboration Grant ALLRP-2023-585940 (DAS), and a Tier-II Canada Research Chair CRC-2020-00098 (DAS).

\bibliography{Info2D_bibliography}

\end{document}